\documentclass{raa}
\usepackage[utf8]{inputenc}
\usepackage[english]{babel}
\usepackage{graphicx,times}
\usepackage{amsmath,amsfonts,amssymb}
\usepackage{threeparttable}
\usepackage{natbib}
\bibpunct{(}{)}{;}{a}{}{,}
\usepackage[colorlinks=true,linkcolor=green,anchorcolor=red,citecolor=blue,filecolor=red,urlcolor=red]{hyperref}

\newcommand{\kms}{km~s$^{-1}$}

\newcommand{\dmm}{$\Delta\mu/\mu$}
\newcommand{\chhhoh}{CH$_3$OH}

\begin{document}
\title{Pattern method for testing variability of physical constants}
\date{}
\volnopage{Vol.0 (20xx) No.0, 000--000}
\setcounter{page}{1}
\author{J. S. Vorotyntseva\inst{1,2}\thanks{Corresponding Authors, these authors contributed equally to this work.}
\and S. A. Levshakov\inst{1}\textsuperscript{*}
\and J. L. Hou\inst{3,4}}
\institute{Ioffe Institute, Politekhnicheskaya Street 26, 194021
St. Petersburg, Russia
\and Department of Physics, St. Petersburg
Electrotechnical University ``LETI'', Prof. Popov Street 5,
197376, St. Petersburg, Russia;
{\it j.s.vorotyntseva@mail.ioffe.ru}
\and Shanghai Astronomical Observatory, CAS, 80 Nandan Road,
Shanghai 200030, PR China
\and School of Astronomy and Space Science, University of Chinese Academy of Sciences, No.19A, Yuquan Road, Beijing 100049, PR China \\
\vs\no
{\small Received 20XX Month Day; accepted 20XX Month Day}}

\abstract{
This paper presents a method for comparing identical 
molecular spectral line patterns that avoids the ambiguity
 associated with the choice of rest-frame reference frequencies 
 when testing the Standard Model of particle physics through 
 a search for spatial and/or temporal variations of the fundamental 
physical  constant $\mu = m_{\rm e}/m_{\rm p}$~-- 
the electron-to-proton mass ratio.
It is shown that the pattern method provides a robust estimate of the 
quantity $\Delta\mu/\mu = (\mu_{obs} - \mu_{lab})/\mu_{lab}$ 
and an uncertainty $\sigma_{\Delta\mu/\mu}$ 
several times smaller than that of 
the traditional radial velocity method.
As an example, the processing of four methanol (CH$_3$OH) emission lines toward 
the dark cloud cores L183 and L1544  using the pattern method is considered.
The obtained $1\sigma$ upper limit on spatial variations of $\mu$ 
at the $1.5\times10^{-8}$ level is the tightest constraint 
established to date using Galactic disk objects.
Prospects for improving the precision of $\Delta\mu/\mu$ 
measurements and reaching the $1\times10^{-9}$ level 
in future astrophysical studies are also discussed.
}

\authorrunning{J. S. Vorotyntseva et al.}
\titlerunning{Pattern method for testing variability of physical constants}
\maketitle

\section{Introduction}
\label{Sec1}

Numerous investigations have been devoted to the search for possible 
variations in fundamental physical constants; 
these include both ground-based measurements and astronomical observations 
of objects in the Galactic disk and high-redshift 
extragalactic sources (for a review, see \citealt{Uzan2025}).
The motivation for these studies stems, on the one hand, 
from the need to test the validity of the Standard Model (SM) of particle 
physics with ever-increasing accuracy  and, 
on the other hand, from the search for possible deviations 
from SM predictions.
Two dimensionless fundamental constants~-- the fine structure constant 
$\alpha = e^2/\hbar c$ and the electron-to-proton mass ratio 
$\mu = m_{\rm e}/m_{\rm p}$~-- are well suited for such tasks
conducted by spectroscopic methods.

Alongside the increasing accuracy of measurements of
 the temporal drift of $\alpha$ using atomic clocks 
 (and, in the near future, possibly nuclear ones based 
 on $^{229m}\text{Th}$ \citep{Thirolf2024}~-- 
which has improved from 
$2.1\times10^{-17}$ yr$^{-1}$ \citep{Godun2014}
to $2.5\times10^{-19}$ yr$^{-1}$  \citep{Filzinger2023}
over the last nine years~-- 
astronomical observations also 
demonstrate a similar trend
toward increased accuracy over the years.

For example, the Lyman and Werner bands of molecular 
hydrogen (H$_2$) constrain the variation of $\mu$ 
on a cosmological timescale to a range from 
$8\times10^{-14}$ yr$^{-1}$ at a redshift of 
$z = 2.811$ (lookback time $t_z \simeq 11.6$ Gyr)  
\citep{Varshalovich1993}
to $6\times10^{-16}$ yr$^{-1}$ 
at $z = 4.22$ ($t_z \simeq 12.5$ Gyr) \citep{Bagdonaite2015}.
Moreover,
a constraint twenty times more stringent is obtained from 
radio-astronomical observations of methanol lines (CH$_3$OH)
at $z = 0.885$ ($t_z \simeq 7.4$ Gyr):
$|\dot{\mu}/\mu| < 3\times10^{-17}$ yr$^{-1}$ 
\citep{Kanekar2015}.

The ultimate  accuracy achieved in measuring the temporal drift of 
$\mu$ during long-term atomic clock experiments is comparable to astronomical 
 results and has improved from 
$3\times10^{-12}$ yr$^{-1}$ \citep{Domnin1986} to approximately
$ (1-2)\times10^{-16}$ yr$^{-1}$ 
\citep{Huntemann2014,Ashby2018,Schwarz2020} 
over the last few decades.
Such significant improvements in the measurement results for 
$\dot{\alpha}/\alpha$ and $\dot{\mu}/\mu$ 
were achieved through the refinement of experimental methods 
for working with atomic clocks and the use of various atomic targets.

As for testing for spatial variations in $\mu$~-- 
which could theoretically be linked to both local gravitational field 
characteristics and the density of baryonic and dark matter~-- 
the strictest constraints on relative changes in 
$\Delta\mu/\mu \equiv (\mu_{obs}-\mu_{lab})/\mu_{lab}$ 
in this regard have been obtained from radio-astronomical observations of 
various molecules in interstellar clouds within the Galactic disk.
The most  stringent upper limits obtained for the deviation 
$\Delta\mu/\mu$ from zero lie in the range of 
$(1-4)\times10^{-8}$ at a $1\sigma$ confidence level 
\citep{Molaro2009,Levshakov2014,Dapra2017,Levshakov2022}.

In these studies, the question of improving the accuracy 
and robustness of astronomical estimates 
of $\Delta\mu/\mu$ has repeatedly arisen.
There are at least three ways to address this problem: 
($i$) increasing spectral resolution and the signal-to-noise ratio, 
($ii$) searching for molecules with spectral lines highly sensitive to small 
changes in $\mu$, and ($iii$) developing new methods for 
processing  observational data that are more robust against various 
systematic errors leading to biased estimates of $\Delta\mu/\mu$.

The present work is primarily devoted to the third possibility.
The proposed method, based on pattern analysis, eliminates the ambiguity 
involved in selecting reference frequencies for molecular lines when 
calculating $\Delta\mu/\mu$~-- frequencies that, in many cases, are 
known with insufficient  accuracy compared to modern 
radio-astronomical measurements.

In the paper, 
Section~\ref{Sec2} presents a detailed description of the pattern method 
and a comparison of the $\Delta\mu/\mu$ errors with those of the 
traditional radial velocity method.
In Section~\ref{Sec3}, the value of $\Delta\mu/\mu$ is calculated 
for two Galactic 
disk clouds~-- L183 and L1544~-- and the reproducibility of the 
found \dmm\  using the pattern method is discussed.
Section~\ref{Sec4} deals with the results obtained  and calculates
 the limiting  accuracy of $\Delta\mu/\mu$ estimates achievable 
using the considered set of methanol (CH$_3$OH) lines.
The conclusion is presented in Section 5, which also briefly discusses 
prospects for future astrophysical measurements of triply deuterated 
(CD$_3$OH) methanol lines in the low-frequency range (1--4 GHz); 
these lines exhibit extremely high sensitivity to small variations in 
$\mu$ compared to all other molecules observed in dense molecular 
clouds of the Galactic disk.
Following this, appendices A and B provide additional technical details 
regarding the correlation of astrophysical measurements and 
frequency scale calibration errors, respectively.


\section{The pattern method and its scope of application}
\label{Sec2}

The idea behind the pattern method to estimate \dmm\
 is quite simple~--
 it is necessary to compare two identical sets (patterns) of spectral lines of
 the same molecule in different molecular clouds  of the Galactic disk.
Then, if the chosen  lines have different sensitivity coefficients to small 
variations of $\mu$, 
the structure of these patterns will diverge from each other
being compared  in their comoving reference frames.
And since only astronomical measured frequencies, $\hat{f}$, 
are used, the laboratory 
rest frame frequencies, $f$, 
and their uncertainties, $\sigma_{f}$,
are excluded from the analysis.

 The pattern method compares $\mu$ between the molecular clouds located at  
different galactocentric distances. 
Therefore, it is applicable for testing $\mu$ on galactic scales.
According to some theoretical models, there may be a link between 
the masses of elementary particles (such as the electron and quarks) 
and the density of dark matter (DM), mediated by the Higgs scalar field
 (e.g.,  \citep{Calmet,Cosme,Crumpler}).
As known, the NFW profile of the
DM density distribution in galaxies predicts an increase in DM density
 in the vicinity of the center and a decrease in the
outskirts \citep{Navarro}. 
Then the hypothesized connection between DM and the Higgs scalar field 
is expected to be of a large-scale nature and should affect the values of \dmm\
 independently of the local density of baryonic matter and/or the
gravitational potential of individual objects.

An alternative procedure,~-- the radial velocity method,~-- is based
on both the astronomical and laboratory frequencies and, thus,  
it includes two types of
uncertainties $\sigma_{\hat{f}}$ and $\sigma_{f}$.
 This method, i.e., a cloud-laboratory comparision, tests 
whether the masses of elementary particles depend on environmental 
conditions, specifically on the local density of baryonic matter and/or 
the local gravitational potential of individual objects,
e.g.,  \citep{Khoury,Olive}.

These two procedures
are described in detail below.

\subsection{Two procedures to estimate \texorpdfstring{\dmm}{Delta mu/mu}}
\label{Sec2-1}

Suppose that  $\Delta\mu/\mu \neq 0$. 
Then  the structure of energy levels in the molecule changes 
leading to a shift of a given  frequency  
in the comoving reference frame, which can be written
at $|\Delta\mu/\mu| \ll 1$ as \citep{Levshakov2011}
\begin{equation}
\tilde{f} = f + q\frac{\Delta\mu}{\mu}\, ,
\label{Eq01}
\end{equation}
where the so-called $q$-factor characterizes the individual sensitivity
of a particular molecular transition to $\mu$-variations. 
The $q$-factors are calculated by quantum-mechanical methods 
\citep{Jansen2011, Levshakov2011, Kozlov2013}
for the molecular transition
$f = E_{u} - E_{\ell}$ between the upper ($E_u$) and lower ($E_\ell$) 
energy states, $q = q_{u}-q_{\ell}$  (in units cm$^{-1}$). 
For convenience, the dimensionless
sensitivity coefficient $Q$ is also often used:
\begin{equation}
Q = \frac{q}{f} = \frac{df/f}{d\mu/\mu}\, ,
\label{Eq02}
\end{equation}
as it follows from (\ref{Eq01}).

\begin{figure}
\centering
\includegraphics[width=0.7\textwidth]{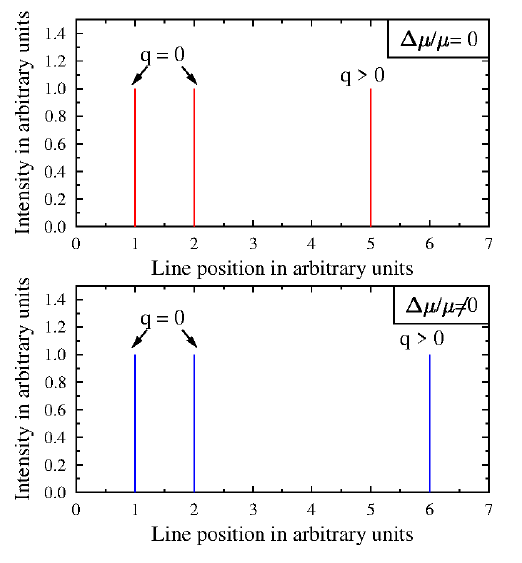}
\caption{\small  Schematic representation of the 
frequency shift of a molecular line with a non-zero 
$q$-factor at $\Delta\mu/\mu > 0$.
}
\label{F1}
\end{figure}

The $q$-factors can be positive, negative or zero.
The individual response of a molecular line with a non-zero $q$-factor 
is schematically shown in Fig.~\ref{F1} for $\Delta\mu/\mu > 0$.
It also illustrates how the structure of the pattern of three lines may 
change if  $\mu$ varies.

Let us now consider 
{\it the pattern method} using the example of 
two interstellar molecular clouds ($a$) and ($b$). 
Let these clouds provide the same set (pattern)
of molecular lines with measured frequencies
$\hat{f}_{1,a}, \hat{f}_{2,a}, \hat{f}_{3,a} \ldots$ toward cloud $(a)$,
and  $\hat{f}_{1,b}, \hat{f}_{2,b}, \hat{f}_{3,b} \ldots$ 
toward cloud $(b)$.
The proper  motions of the molecular clouds with different radial velocities
produce  Doppler shifts of these astronomical  frequencies. 
In this case, as it follows from   (\ref{Eq01}),
one can define two types of radial velocities~--
true, $V$, and apparent, $\tilde{V}$, which are given, in accord with
the radio astronomical convention, by
\begin{equation}
V = c(1 - \hat{f}/\tilde{f}),\,\,\,\,\, \tilde{V} = c(1 -  \hat{f}/f)\, ,
\label{Eq03}
\end{equation}
and $c = 299792.458$ \kms\ is the speed of light\footnote{It should be noted 
that the terms ``true'' and ``apparent'' radial velocity, as used in (\ref{Eq03}), 
also incorporate the contribution from gravitational redshift~-- 
an effect that equally influences all spectral lines of a given molecule, 
provided those lines trace the same regions within a molecular cloud.}.

\noindent
The difference between them is
\begin{equation}
\frac{V}{c} - \frac{\tilde{V}}{c} \approx Q\frac{\Delta\mu}{\mu}\, , 
\label{Eq04}
\end{equation}
since $|\Delta\mu/\mu| \ll 1$.

\noindent
Equation (\ref{Eq04}) leads to definition of \dmm\ from 
a pair of molecular lines (observed in one cloud) 
with the measured apparent radial velocities $\tilde{V}_1$ and
$\tilde{V}_2$ \citep{Levshakov2011}:
\begin{equation}
\frac{\Delta\mu}{\mu} = \frac{\tilde{V}_1 - \tilde{V}_2}{c(Q_2-Q_1)}\, .
\label{Eq05}
\end{equation}

The pattern method deals with molecular frequencies corrected for
the Doppler shift, i.e., with $\tilde{f}$ values from (\ref{Eq01}).
For this correction
one may select  a few 
transitions of a given molecule with  small  sensitivity coefficients, $|Q| \la 1$, 
say $\{f_r\}^p_{r=1}$,
and calculate the  corresponding weighted mean values 
$V_a = \langle V_{r,a} \rangle$ and 
$V_b = \langle V_{r,b} \rangle$, where
\begin{equation}
V_{r,\gamma} = c(1 - {\hat{f}_{r,\gamma}}/{f_{r}})\, ,  
\label{Eq06}
\end{equation}
 Here index $\gamma$ 
stands for molecular cloud $(a)$ or $(b)$, $r$~-- for reference lines,
and we used approximation $V \approx \tilde {V}$ from (\ref{Eq04}). 

Now we can compare 
the frequency difference
between, e.g., the first and the second lines in  cloud $(a)$, say
($\tilde{f}_{1,a} - \tilde{f}_{2,a})$,
and  their analogue in  cloud $(b)$, 
(${f}_{1,b} - {f}_{2,b})$,
after converting the specified astronomical
 frequencies into the comoving reference frames of these clouds:
\begin{equation}
\tilde{f}_{i,\gamma} = \frac{\hat{f}_{i,\gamma}}
{1-{V_\gamma}/c},\,\,\,\,\,
 i \in \{ 1, 2 \} ;\,\,
\gamma \in \{ a, b\}\, .
\label{Eq07}
\end{equation}
 
Substituting $\tilde{f}$ values into the differences 
($\tilde{f}_{1,a} - \tilde{f}_{2,a})$  and 
($\tilde{f}_{1,b} - \tilde{f}_{2,b})$  in accord with (\ref{Eq01}) 
and subtracting them from each other, one obtains
\begin{equation}
(\tilde{f}_{1,a} -  \tilde{f}_{2,a})  - (\tilde{f}_{1,b} -  \tilde{f}_{2,b}) 
= (q_1 - q_2)\frac{\Delta\mu_{a,b}}{\mu}\, ,
\label{Eq08}
\end{equation}
where
\begin{equation}
\frac{\Delta\mu_{a,b}}{\mu} \equiv \frac{\mu_a - \mu_b}{\mu_{lab}} \, ,
\label{Eq09}
\end{equation}
and $\mu_a$, $\mu_b$ are the corresponding values of the parameter 
$\mu$ in clouds $(a)$ and $(b)$, respectively,
 and $\mu_{lab}$ is its terrestrial value.

Thus, the direct dependence on the laboratory frequencies $f_1$ 
and $f_2$ and their uncertainties 
is eliminated  and the ratio $\Delta\mu_{a,b}/\mu$  is given by
\begin{equation}
\frac{\Delta\mu_{a,b}}{\mu} \equiv \varphi_{\rm II} = 
\frac{ (\tilde{f}_{1,a} -  \tilde{f}_{2,a})  - (\tilde{f}_{1,b} -  
\tilde{f}_{2,b})}{q_1 - q_2}  \,  .
\label{Eq10}
\end{equation}

On the other hand, 
{\it the radial velocity method} estimates \dmm\ by 
calculating the difference in radial
velocities (e.g., $\tilde{V}_1$ and $\tilde{V}_2$) between 
a pair of molecular lines
with different sensitivity coefficients $Q_1$ and $Q_2$ which are
observed toward the same molecular cloud.
Let us rewrite equation (\ref{Eq05})  by defining 
the function $\varphi_{\rm I}$:
\begin{equation}
\frac{\Delta\mu}{\mu} \equiv \varphi_{\rm I} = 
\frac{ (\tilde{V}_{1} -  \tilde{V}_{2})}{c(Q_2 - Q_1)}\,  ,
\label{Eq11}
\end{equation}
 where as in (\ref{Eq03})
\begin{equation}
\frac{\tilde{V}_{i} }{c}  = 1 - \frac{\hat{f}_i}{f_{i}}, \, \,\,\, 
 i \in \{1,2\}\,  .
\label{Eq12}
\end{equation}

\noindent
Both functions $\varphi_{\rm II}$ and $\varphi_{\rm I}$ from
(\ref{Eq10}) and (\ref{Eq11}) 
achieve minimal errors when the selected pairs of lines have the 
largest  differences between the $q$-factors or 
between the sensitivity coefficients $Q$.

\subsection{Errors of \texorpdfstring{\dmm}{Delta mu/mu}\ in the pattern 
and radial velocity methods}
\label{Sec2-2}

We can compare uncertainties of \dmm\  associated with the pattern method, 
$\sigma_{\rm I}$, and the radial velocity method
$\sigma_{\rm II}$.

First of all, it should be noted that the statistical error,
$\sigma_{stat}$, 
of the centroid of a continuous Gaussian distribution, 
approximated by histogrammed and uncorrelated
data with equally spaced intervals (channels),
can amount to a fraction of the channel width, 
$\Delta_{ch}$,
even at a  relatively moderate signal-to-noise ratio, $SNR \sim 10$ 
\citep{Landman1982}:
\begin{equation}
\sigma_{stat} = 0.7\frac{\Delta_{ch}}{SNR}\sqrt{M}\, ,
\label{Eq13}
\end{equation} 
where $M = FWHM/\Delta_{ch}$ is  full linewidth at half maximum 
$(FWHM)$
in units of channel width. For instance, at $\Delta_{ch} = 50$ kHz and
$FWHM \simeq 130$ kHz (see Sec.~\ref{Sec3}), 
$\sigma_{stat} \simeq \frac{1}{9}\Delta_{ch}$.

However, the binning effect in
the histogrammed data can degrade the ability to accurate determine 
$\sigma_{stat}$ despite the increasing values of $SNR$.
As shown by \citet{Valentine1996}, 
if the number of channels in the histogram 
decreases, then the binning effect becomes significant and, thus, 
we can conclude that the theoretical uncertainty
(\ref{Eq13}) no longer accurately predicts the true centroid error.
Besides, at very high signal-to-noise ratios,  
various systematic imperfections associated with instrumental distortions, 
as well as correlations between detected quantities in adjacent channels, 
hinder measurements of $\sigma_{stat}$  with very high precision
that would stem from (\ref{Eq13}).
Therefore, using formula  (\ref{Eq13}) has limits of application.
Nevertheless, to  avoid this obstacle and to
 use  (\ref{Eq13}) over a wide range of $SNR$ values and
 different channel widths,
we can propose a slight correction to this formula  
by adding a penalty term to the right-hand side:
\begin{equation}
\sigma^{corr}_{stat} = \sigma_{stat} + \frac{1}{\eta} \Delta_{ch}\, .
\label{Eq14}
\end{equation}
For a given spectral line, the parameter $\eta$ can be estimated 
by, e.g., bootstrap methods\footnote{In essence, $\eta$ is 
a penalty function that depends on quantization noise, 
clock jitter,
inter-channel correlations, artificial single-channel spikes, etc.}.
Usually $\eta \sim 2-3$, 
but sometimes it can be  roughly three  times larger
depending on the quality of the spectral data
at hand (see Sec.~\ref{Sec3-1}).

The statistical errors $\sigma_{\rm II}$ and
$\sigma_{\rm I}$ can be found by the following calculations.
We can rewrite the expression of 
$\varphi_{\rm I}$ in (\ref{Eq11}) as 
\begin{equation}
\varphi_{\rm I}  = 
\frac{\hat{f}_1f_2 - \hat{f}_2f_1 }{q_1f_2, - q_2f_1}\, ,
\label{Eq15}
\end{equation}
which shows that both functions $\varphi_{\rm I}$ and 
$\varphi_{\rm II}$ depend on
four parameters: $\varphi_{\rm I} = \varphi_{\rm II}(\hat{f}_1, 
\hat{f}_2, f_1, f_2)$
and $\varphi_{\rm II} = \varphi_{\rm I}(\tilde{f}_{1,a}, 
\tilde{f}_{2,a}, \tilde{f}_{1,b}, \tilde{f}_{2,b})$.
By applying the error propagation formula for a multivariate function 
\citep{Cohen1965}
and calculating the partial derivatives of $\varphi_{\rm I}$ 
and $\varphi_{\rm II}$, 
we find the errors being sought:
\begin{equation}
\sigma_i  = \left[ \sum^4_{j=1}
\left(\frac{\partial \varphi_i}{\partial x_j}\right)^2\sigma^2_{x_j} 
\right]^{1/2}\, , 
\,\,\,\,\, i \in \{ {\rm I}, {\rm II} \}\, .
\label{Eq16}
\end{equation}
Here the variables $x_j$ (and their errors, $\sigma_{x_j}$)
stand for the above-listed 
parameters of functions $\varphi_{\rm II}$ and 
$\varphi_{\rm I}$.

\begin{figure}
\centering
\includegraphics[trim=8bp 24bp 328bp 563bp,clip,width=0.65\textwidth]{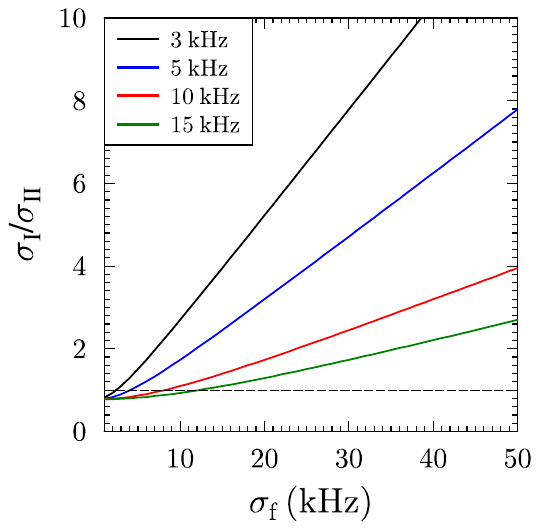}
\caption{\small  Comparison of the errors of the pattern method,
$\sigma_{\rm II}$, and the radial velocity method,
$\sigma_{\rm I}$, for a pair of lines with frequencies of 97 and 109 GHz 
and corresponding sensitivity coefficients of 1.0 and 4.6
when laboratory errors, $\sigma_{f}$, 
are ranging from 1 to 50 kHz
and astronomical errors, $\sigma_{\hat {f}}$, indicated in the insert.
The dashed horizontal line marks the conditions when both methods 
deliver  the same errors,
$\sigma_{\rm I}/\sigma_{ \rm II} = 1$.
}
\label{F2}
\end{figure}

A comparison of these errors $\sigma_{\rm II}$ and $\sigma_{\rm I}$
 is shown 
in Fig.\ref{F2} for different values of laboratory 
frequency uncertainties, $\sigma_{f}$, 
ranging from 1 to 50 kHz
and several typical values of measurement errors of astronomical frequencies, 
$\sigma_{\hat{f}}$.
The given illustrative curves  in Fig.~\ref{F2}
for a pair of lines with frequencies of 97 and 109 GHz and
corresponding sensitivity coefficients of 1.0 and 4.6 
(see Sec.~\ref{Sec3})
show that both methods become 
comparable in  precision if only the errors of laboratory 
and astronomical frequencies are equalized,
otherwise the pattern method 
provides several times higher  precision for 
$\sigma_{\hat{f}} < \sigma_{f}$.

 The example shown in Fig.~\ref{F2},  relates to the precision~-- 
rather than the accuracy~-- of the estimates of \dmm.
The accuracy can also depend on systematic biases.
However, both methods are equally subject to the same systematic 
errors inherent in astronomical observations, whereas the radial velocity method 
also incorporates systematic errors of laboratory origin. 

Next, let us consider the following point. The application of the 
pattern method requires the 
conversion of the observed frequencies $\hat{f}_{i,m}$
into the comoving reference  frame  $\tilde{f}_{i,m}$
in accord with (\ref{Eq07}).
Therefore, the question arises how the pattern of selected 
molecular lines in clouds $(a)$ and $(b)$ may be disturbed due to 
inaccurate values of the corresponding radial velocities
$V_a$ or $V_b$.
To answer this question, consider, e.g.,  
two lines of the pattern $(a)$ with
frequencies $\tilde{f}_{1,a}$ and $\tilde{f}_{2,a}$ and 
calculate how the difference between these frequencies, 
$\Delta \tilde{f}_a$, will be distorted due to  a shift of $V_a$.
The frequency difference $\Delta \tilde{f}_a$ is given by
\begin{equation}
\Delta \tilde{f}_a   = \frac{\hat{f}_{1,a} - \hat{f}_{2,a}}{1 -V_a/c} 
= \frac{\Delta \hat{f}_a}{1 -V_a/c}\, .
\label{Eq17}
\end{equation}
Assuming that $\hat{f}_{1,a}$ and $\hat{f}_{2,a}$ are certain numbers, 
the distortion of $\Delta \tilde{f}_a$ 
 (i.e., shrinking or stretching of a frequency segment) 
due to  changes in $V_a$
is given by:
\begin{equation}
d(\Delta \tilde{f}_a)  = 
\frac{\Delta \hat{f}_a}{(1 -V_a/c)^2} \frac{dV_a}{c} \approx 
\Delta \hat{f}_a (1 +2V_a/c) \frac{dV_a}{c}\, .
\label{Eq18}
\end{equation}
The radial velocities of the molecular clouds of the Galactic disk 
lie in the range  $|V_a| < 100$~\kms, which means that 
the value of $2V_a/c$ can be neglected. As a result, we get
\begin{equation}
d(\Delta \tilde{f}_a)   \approx \Delta \hat{f}_a \frac{dV_a}{c}\, .
\label{Eq19}
\end{equation}
 If we require the distortion $d(\Delta \tilde{f}_a)$ 
to be smaller than the channel width, $\Delta_{ch}$, 
and replace the differential $dV_a$ with a finite difference
$\Delta V_a$, the following constraint is imposed on  
the radial velocity error:
\begin{equation}
\Delta {V_a}  < c\frac{\Delta_{ch}}{\Delta \hat{f}_a}\, .
\label{Eq20}
\end{equation}
Here, for definiteness, $\Delta \hat{f}_a > 0$. 

 Since, as a rule,  $\Delta \hat{f}_a \la 10$ GHz,
the uncertainty $\Delta V_a$ 
for a channel width of $\Delta_{ch} = 50$~kHz (see Section~\ref{Sec3-1})
must be less than 1.5 \kms.
This means that the distortion  $d(\Delta\tilde{f}_a)$ 
does not exceed the channel width,
and we can neglect the errors of $\leq 1.5$ \kms\ associated 
with determining the reference radial velocity $V_a$.

However, the structure of the pattern, i.e., 
the frequency intervals $\Delta \tilde{f}$ 
between the lines of the pattern, can be influenced by 
the so-called {\it Doppler noise}, caused by hidden blends 
with other emission lines of small amplitudes, randomly 
located near one or another line of the pattern, or by 
instrumental imperfections.
At moderate $SNR$  values $(\sim 10)$ 
such hidden blends are difficult to discern, 
but they can shift the center of a pattern line 
in one direction or another randomly.
Therefore, the differences $\Delta \tilde{f}$, 
in the general case, should contain two components  
\citep{Levshakov2010}:
\begin{equation}
\Delta \tilde{f} = (\Delta \tilde{f})_\mu + 
(\Delta \tilde{f})_{dop}\, , 
\label{Eq21}
\end{equation}
where the first term $(\Delta \tilde{f})_\mu$ 
is associated with 
the $\mu$ variation, and the second term 
$(\Delta \tilde{f})_{dop}$~--  
with the Doppler noise.

\noindent
Since the second term is random, its average value in 
a sample of several pairs of 
$\Delta \tilde{f}$ should be close to zero, but
the variation of $\Delta \tilde{f}$ 
in this sample is equal to
\begin{equation}
Var(\Delta \tilde{f}) = 
Var[(\Delta \tilde{f})_\mu] + 
Var[(\Delta \tilde{f})_{dop}]\, . 
\label{Eq22}
\end{equation}

The Doppler noise dispersion can be minimized 
by appropriately choosing molecular lines that 
have Gaussian-like profiles and lie in sufficiently 
narrow frequency ranges that can be observed 
simultaneously to eliminate systematic frequency scale 
calibration errors between different subbands.

Everything said above regarding Doppler noise 
is fully applicable to the radial velocity method, 
in which the differences $\Delta \tilde{V}$ 
are also split into two components:
\begin{equation}
\Delta \tilde{V} = 
(\Delta \tilde{V})_\mu + 
(\Delta \tilde{V})_{dop}\, . 
\label{Eq23}
\end{equation}

The calculation of the errors $\sigma_{\rm II}$ or 
$\sigma_{\rm I}$ for the final result~--
the weighted mean estimate of \dmm~-- 
in both the pattern method and in the radial velocity method depends 
on how the samples of differences $\Delta \tilde{f}$ or 
$\Delta \tilde{V}$ are formed.
For example, if one selects differences with non-repeating indices 
from a sequence of independent random variables (measured astronomical 
line frequencies),
\begin{equation}
\tilde{f}_0, \tilde{f}_1,  \tilde{f}_2,  \tilde{f}_3, \ldots
\label{Eq24}
\end{equation}
then these differences 
\begin{equation}
\tilde{f}_0 - \tilde{f}_1,  \tilde{f}_2  -  \tilde{f}_3, \ldots
\label{Eq25}
\end{equation}
will also be independent random variables.
Consequently, the errors  $\sigma_{\rm II}$ or 
$\sigma_{\rm I}$ 
are calculated via equation (\ref{Eq16}).
Only in this case the functions $\varphi_{\rm I}$ and 
$\varphi_{\rm II}$ will  have the form
\begin{equation}
\Phi_i = \frac{1}{W_i}\sum^n_{j=1} w_{ij}\varphi_{ij},\,\,\,\,\,
i \in \{ {\rm I}, {\rm II} \}
\label{Eq26}
\end{equation}
in which the summation is performed over the number of selected 
differences $\Delta \tilde{f}$ or $\Delta \tilde{V}$, 
and the weight factors $w_{ij}$ form the sums 
$W_i = \sum^n_{j=1} w_{ij}$.

However, if differences are formed with respect to a reference line, e.g., 
$\tilde{f}_0$, then,  in clouds $(a)$ and $(b)$,
 the sequence of values 
\begin{equation}
\tilde{f}_0 - \tilde{f}_1,\,  \tilde{f}_0  -  \tilde{f}_2,\,  
\tilde{f}_0  -  \tilde{f}_3,\, \ldots
\label{Eq27}
\end{equation}
will no longer be statistically independent, 
and when calculating errors $\sigma_{\rm II}$ or $\sigma_{\rm I}$, 
it is necessary to take into account the correlations between the 
individual terms of series (\ref{Eq27}).

To derive the relevant formulas, it is convenient to introduce 
the following notation.
\begin{equation}
\left(\frac{\Delta\mu_{a,b}}{\mu}\right)_i = 
\frac{(\tilde {f}_{0,a}-\tilde {f}_{i,a}) - 
(\tilde {f}_{0,b}-\tilde {f}_{i,b})}{q_0-q_i} \equiv
\alpha_i - \beta_i\, ,
\label{Eq28}
\end{equation}
where the index $i \in  \{1, 2, \ldots, \}$ marks pairs of 
the frequency differences from 
the series (\ref{Eq27}).

\noindent
The weighted mean value is then defined as
\begin{equation}
\langle \frac{\Delta\mu_{a,b}}{\mu}\rangle \equiv s =
\frac{1}{W}\sum^n_{i=1} w_i(\alpha_i - \beta_i) .
\label{Eq29}
\end{equation}

\noindent
The uncertainties $\sigma_{\alpha_i}$ and $\sigma_{\beta_i}$
are dependent on the measured astronomical errors:
\begin{equation}
\sigma_{\alpha_i} = \frac{\sqrt{\sigma^2_{\tilde {f}_{0,a}} + 
\sigma^2_{\tilde {f}_{i,a}}}}{q_0-q_i} \,\,\, , \,\,\,
\sigma_{\beta_i} = \frac{\sqrt{\sigma^2_{\tilde {f}_{0,b}} + 
\sigma^2_{\tilde {f}_{i,b}}}}{q_0-q_i}\, ,
\label{Eq30}
\end{equation}
Thus, the dispersion of the difference $(\alpha_i - \beta_i)$ in 
(\ref{Eq29}) is
\begin{equation}
\sigma^2_{\alpha_i-\beta_i} = \sigma^2_{\alpha_i} + 
\sigma^2_{\beta_i}\, ,
\label{Eq31}\,
\end{equation}
accordingly, the weights are
\begin{equation}
w_i = \frac{1}{\sigma^2_{\alpha_i-\beta_i}}\, ,
\label{Eq32}
\end{equation}
and $W$ 
represents their sum, $W = \sum^n_{i=1}w_i$.

For correlated quantities 
$\alpha_1, \alpha_2, \ldots, \alpha_n$ and 
$\beta_1, \beta_2, \ldots, \beta_n$,
using the error propagation formula from \citep{Cohen1965} and
the definition of the function 
$s$ in (\ref{Eq29}),
we write the variance of the weighted mean $\sigma^2_s$
for the pattern method:
\begin{multline}
\sigma^2_s = \sum^n_{i=1}\left[ \left(\frac{\partial s}{\partial \alpha_i} 
\right)^2 \sigma^2_{\alpha_i} + \left(\frac{\partial s}{\partial \beta_i} 
\right)^2 \sigma^2_{\beta_i}\right] + \\
2\sum_{i<j}\left( \kappa^a_{i,j}
\frac{\partial s}{\partial \alpha_i}\sigma_{\alpha_i}
\frac{\partial s}{\partial \alpha_j}\sigma_{\alpha_j} +
\kappa^b_{i,j}
\frac{\partial s}{\partial \beta_i}\sigma_{\beta_i}
\frac{\partial s}{\partial \beta_j}\sigma_{\beta_j}\right) .
\label{Eq33}
\end{multline}
The correlation coefficients 
$\kappa^a_{i,j}$ and $\kappa^b_{i,j}$
appearing in this expression are equal to
\begin{equation}
\kappa^\gamma_{i,j} = 
\left[ \left(1+
{\sigma^2_{\tilde {f}_{i,\gamma}}}/
{\sigma^2_{\tilde {f}_{0,\gamma}}} \right)  \left(1+
{\sigma^2_{\tilde {f}_{j,\gamma}}}/
{\sigma^2_{\tilde {f}_{0,\gamma}}} 
\right) \right]^{-1/2}\, ,
\label{Eq34}
\end{equation}
where the index $\gamma \in \{ a, b \}$ refers to one of the clouds
$(a)$ or $(b)$.
The derivation of the form of 
the correlation coefficient $\kappa_{i,j}$ is given in Appendix A.

After calculating the partial derivatives  
$\partial s/\partial \alpha_i$ and $\partial s/\partial \beta_i$
and substituting them into (\ref{Eq33}), 
the first sum in that equation takes the form
\begin{equation} 
\frac{1}{W^2} \sum^n_{i=1}\left[
\frac{\sigma^2_{\alpha_i}}
{(\sigma^2_{\alpha_i} + \sigma^2_{\beta_i})^2} +
\frac{\sigma^2_{\beta_i}}
{(\sigma^2_{\alpha_i} + \sigma^2_{\beta_i})^2}\right] =
\frac{1}{W}\, .
\label{Eq36}
\end{equation}
Consequently, in the case of correlated data, the error
of the weighted mean is given by
\begin{equation}
\sigma_s =  
\left[\frac{1}{W} + \frac{2}{W^2}\sum_{i<j}
\frac{\kappa^a_{i,j}\sigma_{\alpha_i}\sigma_{\alpha_j} +
\kappa^b_{i,j}\sigma_{\beta_i}\sigma_{\beta_j}}
{(\sigma^2_{\alpha_i}+\sigma^2_{\beta_i})
(\sigma^2_{\alpha_j}+\sigma^2_{\beta_j}) }
\right]^{1/2}\, .
\label{Eq37}
\end{equation}

Practical estimates of \dmm\ 
using methanol lines observed 
in the spectra of Galactic molecular clouds 
are considered in the next section.


\section{Estimating \texorpdfstring{$\Delta\mu/\mu$}{Delta mu/mu} in the Galactic disk}
\label{Sec3}

This section provides examples of \dmm\ estimates 
at large galactocentric distances ($D_{GC} \ga 4$ kpc)
using both the pattern  and radial velocity methods.
For this purpose, two molecular clouds, 
L183 \citep{Lattanzi2020} and L1544 \citep{Bizzocchi2014}, 
which are part of the giant  molecular complex in Taurus, 
were selected.
The clouds belong to 
 the Lynds catalog of cold molecular clouds \citep{Lynds1962}:
L183 (also known as L134N), located at the 
galactocentric distance $D_{GC}$ = 8.25 kpc, and L1544~--
at $D_{GC}$ = 8.48 kpc 
(for the Solar System,  $D_{GC} = 8.34$ kpc \citep{Mege2021}).
The heliocentric distances of L183 and L1544 are 
approximately 0.11 kpc \citep{Franco1989} and 0.17 kpc  \citep{Galli2019},
respectively.
The analysis is based on several methanol  (\chhhoh) emission  lines
 which were observed toward these objects.

This selection is based on the fact that the methanol lines in cold 
molecular clouds ($T_{kin} \sim 10$ K) 
are quite narrow and strong, which allows us to measure
accurately the line position and hence \dmm.
Both the objects, L183 and L1544, are relatively quiet
and low-mass pre-stellar  (starless) cores
with a similar physical structure and without complex dynamical flows
\citep{Lattanzi2020}.  
Their masses $M \sim 10M_\odot$, central gas density 
$n_{{\rm H}_2} \sim 10^6 - 10^7$ cm$^{-3}$, and central kinetic 
temperature $T_{kin} \sim 6-8$ K   
\citep{Lattanzi2020,Sipila2022}.

\subsection{{Observations and line selection}}
\label{Sec3-1}

Briefly, the spectral data relevant to the present work were obtained 
during observations of L183 \citep{Lattanzi2020} and L1544
\citep{Bizzocchi2014} 
with the IRAM 30-m telescope\footnote{The Institute for 
Radio Astronomy in the
Millimeter Range (IRAM) is an international research 
institute and Europe's leading center for radio astronomy.} 
using the EMIR  {\it E090} receiver at 3 mm.
The FTS spectrometer in high-resolution configuration was used 
as backend
with an unsmoothed spectral resolution
(channel width) of $\Delta_{ch} = 50$ kHz.   
The frequency-switching observing mode was applied since molecular
emission lines were narrow, of a few channel width only.
The coordinates of the objects  are listed in Table \ref{T1}.

\begin{table*}[ht!]
\centering
\caption{Coordinates (J2000) of the dense cores L183 and
L1544~-- Right Ascension ($R.A.$) and Declination ($Dec.$). }
\label{T1}
\begin{tabular}{ l c c c }
\hline\\[-5pt]
{\bf Object}&$R.A.$&$Dec.$ & Ref.\\
\hline
{\bf L183}& $15^{\rm h}54^{\rm m}08.\!^{\rm s}06$&$-02^{\circ}52^{\prime}10.\!^{\prime\prime}00$ 
& \citet{Lattanzi2020} \\
{\bf L1544}& $05^{\rm h}04^{\rm m}17.\!^{\rm s}21$&$+25^{\circ}10^{\prime}42.\!^{\prime\prime}08$ 
& \citet{Bizzocchi2014} \\
\hline
\end{tabular}
\end{table*}

\begin{table*}[ht!]
\centering
\caption{Spectroscopic parameters of the selected 
CH$_3$OH transitions. 
The 1$\sigma$ errors
in the last digits are shown in parentheses. }
\label{T2}
\begin{tabular}{c l c c c c c}
\hline\\[-5pt]
No.&\multicolumn{1}{l}{Transition} & $f^a$,& $f^b$, &
$E^c_u$,& $A^c_{u\ell}$, & $Q^d$\\
 & $J_{K_u} \to J_{K_l}$ & MHz & MHz & K & ($10^{-5}$ s$^{-1}$) \\
\hline
1&{$2_{-1} \to 1_{-1}E$}&96739.358(2) &
96739.362(5) & 12.5 & 0.2558  &1.00(2) \\   
2&{$2_{0} \to 1_{0}A^+$}&96741.371(2) & 
96741.375(5) & 7.0 & 0.3408 &1.00(2) \\ 
3&{$2_{0} \to 1_{0}E$}&96744.545(2) &
96744.550(5) & 20.1 & 0.3407 &1.00(2) \\ 
4&{$0_{0} \to 1_{-1}E$}&108893.945(12) &
108893.963(7) & 13.1 & 1.4788 &4.6(2) \\ 
\hline
\multicolumn{7}{l}{\footnotesize $^a$Calculated
frequencies \citep{Xu2008}. $^b$Measured frequencies 
\citep{Muller2004}. }\\
\multicolumn{7}{l}{\footnotesize $^c$Data are taken from 
LAMBDA database: {\it http://home.strw.leidenuniv.nl/$\sim$moldata/}}\\
\multicolumn{7}{l}{\footnotesize   
$^d$Errors of $Q$ are calculated in the present work using our 
procedures described in}\\
\multicolumn{7}{l}{\footnotesize  
\citet{Levshakov2011} and   \citet{Vorotyntseva2024a,Vorotyntseva2024b}. }
\end{tabular}
\end{table*}

The methanol emission line spectra toward L183 and L1544
contain a number of common transitions suitable for \dmm\
estimations by the pattern method.
Among them we selected three lines at 97 GHz 
with the sensitivity coefficients $Q=1.0$, and one 
more sensitive to $\mu$-variations line at 109 GHz
with $Q=4.6$ which are listed in Table~\ref{T2}.
The first column of this table shows the line number, 
the second~-- quantum numbers~--
the total angular momentum $J$ and  
its projection $K$ onto the symmetry axis of the molecule  
for the upper $u$ and lower $\ell$ levels, the third 
and fourth columns represent, respectively, 
the theoretically calculated frequencies \citep{Xu2008} which were used
in \citet{Lattanzi2020}, and the measured laboratory frequencies 
\citep{Muller2004} adopted in \citet{Bizzocchi2014}. 
Columns 5 and 6 give the energy of the upper levels $E_u$ and
the Einstein coefficients $A_{u\ell}$.  
The last column contains 
the sensitivity coefficients $Q$ taken from \citet{Jansen2011}
where $K_\mu = -Q$.

A comparison of the frequencies from the third and fourth columns shows
that for the three lines at 97 GHz 
the laboratory measurements  \citep{Muller2004} 
agree well within the $1\sigma$ uncertainty interval with the theoretically
calculated frequencies  \citep{Xu2008}, 
while the deviation for the 109 GHz line amounts to $1.3\sigma$.
It is unclear what accounts for this slight discrepancy in frequencies
for the 109 GHz line~-- whether it stems from inaccuracies in theoretical 
calculations or from an underestimated margin of error in laboratory measurements.
The line centroid may, in principle, be shifted by 
the underlying hyperfine structure of   
methanol lines. 
However, model calculations performed in \citet{Dapra2017} for the 
$2_0 \to 1_0 A^+$  transition at 96.741 GHz (Table~\ref{T2})
 showed that centroid shifts caused by the underlying hyperfine components  
 do not exceed the kHz level.

All the detected methanol lines toward L183 and L1544 were well
described by a single Gaussian profile which has three fitting
parameters: the central radial velocity $V_{LSR}$,
the full linewidth at half maximum $FWHM$, and the line 
peak intensity expressed in units of the main beam brightness
temperature $T_{mb}$.
The fitting parameters for the selected methanol transitions 
are listed in Table~\ref{T3}. 

For L183, all the fitting parameters are taken from Table~B.1 in
 \citet{Lattanzi2020}.
However, the radial velocity  and the linewidth errors for the first two 
lines in L183 require explanation.
The precision in 
columns 8 and 9 of Table B.1 in \citet{Lattanzi2020} is limited  
to two decimal places, and these places show zeros if the 
measured errors  are less than one-hundredth of \kms.
Therefore, we assigned 0.01 km~s$^{-1}$ 
 as an upper-bound conservative error in this case.
Given that the channel width at a frequency of 97 GHz is 
$\Delta_{ch} = 0.155$ \kms, this error amounts to 
$\frac{1}{16} \Delta_{ch}$, which is acceptable at $SNR \simeq 140$ and 190.

As for  L1544, the values of $V_{LSR}$ and $FWHM$ 
are taken from Table~2 of \citet{Bizzocchi2014}, but $T_{mb}$~-- from the  
line profiles shown in Fig.~3 of the cited paper. 
According to this paper, the spectrum $rms$ is $\simeq 3$ mK, that
allows us to estimate the $SNR$ values given in column 5 of Table~\ref{T3}. 
For the first three lines in column 3,
\citet{Bizzocchi2014} provide an average value
of the linewidth, $FWHM$.

Since line centroid errors are critically 
important for evaluations of \dmm, it is necessary 
to note the extremely small values of these errors 
measured in L1544 in \citet{Bizzocchi2014}.
Thus, the channel widths on the velocity scale are 
$\Delta_{ch} = 0.155$ and 0.138 \kms\ at 97 and 109 GHz, respectively.
Therefore, expressed as fractions of the channel width, the resulting errors 
$\sigma_{V_{LSR}}$
are $\frac{1}{310}, \frac{1}{388},  \frac{1}{39}$, and  $\frac{1}{53}$
 for lines 1,2, 3, and 4, respectively.
It seems to be a purely numerical effect
(see column 6 in Table~\ref{T3} where the corresponding calculated errors
using (\ref{Eq13}) are shown) 
 that compels us to assign 
a conservative error of 0.01 \kms\ to all four methanol lines, 
just as in the case of L183.

The histogrammed data implicitly imply that the frequencies
are located on the channel midpoint.
This assumption leads to errors in calculating the 
first (line centroid) and second (linewidth) moments of the 
underlying distributions (spectral lines),  
in particular, those  listed in Table~\ref{T3}. 
Monte Carlo modeling in  \citet{Valentine1996} confirms that
the pseudo-experimental centroid standard deviation
$\sigma_{V}$ and the standard deviation of the linewidth 
$\sigma_{FWHM}$  diverge slightly from the
theoretically predicted values for the continuous Gaussian distribution,
diverging by about 5\% at $FWHM = 2.1\Delta_{ch}$ for the line
centroid, and $\sim 5$\% at $FWHM = 9\Delta_{ch}$ for the linewidth.
At $FWHM < 9\Delta_{ch}$, the theoretical and pseudo-experimental 
values of the standard deviation $\sigma_{FWHM}$ diverge rapidly, 
reaching  $\sim 9$\% at  $FWHM = 2.1\Delta_{ch}$.
From this it follows, for example, 
that since the linewidths in L183 and L1544 are 2.5-3$\Delta_{ch}$,
the parameter $\eta$ in (\ref{Eq14}) can be of the order of 10.

Constraints on $\eta$ of the same order of magnitude arise 
from the frequency-scale calibration error between subbands, 
as discussed in Appendix B. 
Therefore, the choice of the error of 0.01 \kms\ 
can be considered fully justified.

\begin{table*}[ht!]
\centering
\caption{Fitting parameters (columns 2-4)
of the selected CH$_3$OH transitions
observed toward L183 \citep{Lattanzi2020} and L1544 
\citep{Bizzocchi2014}.
The lines are  numbered according to Table~\ref{T2}.
Column 6 shows the errors of radial velocities, $\sigma_{stat}$, 
calculated  using formula (\ref{Eq13}).
Indicated in columns 2 and 3 are $1\sigma$ statistical errors.
}
\label{T3}
\begin{tabular}{c c c c c c}
\hline\\[-5pt]
No.& $V_{LSR}$, & $FWHM$, & $T_{mb}$, & $SNR$ & $\sigma_{stat}$, \\
& km s$^{-1}$ & km s$^{-1}$ & mK & & km s$^{-1}$ \\
\hline
\multicolumn{6}{c}{\bf L183 }\\
 1 & $2.39\pm0.01^a$ & $0.48\pm0.01^a$ & 1311 & 142 & 0.0013 \\
 2 & $2.39\pm0.01^a$ & $0.49\pm0.01^a$ & 1661 & 187 & 0.0010 \\
 3 & $2.41\pm0.01$ & $0.42\pm0.02$ & 174 & 21 & 0.0085 \\
 4 & $2.35\pm0.01$ & $0.42\pm0.02$ & 226 & 24 & 0.0070 \\
 
\multicolumn{6}{c}{\bf L1544 }\\
1 & $7.1808\pm0.0005$ & $0.3888\pm0.0004$ & 100 & 300 & 0.0006\\
2 & $7.1804\pm0.0004$ & $0.3888\pm0.0004$ & 122 & 367 & 0.0005 \\
3 & $7.194\pm0.004$ & $0.3888\pm0.0004$ & 11 & 33 & 0.0052 \\
4 & $7.1723\pm0.0026$ & $0.35\pm0.05$ & 20 & 60 & 0.0026 \\
\hline
\multicolumn{6}{l}{\footnotesize $^a$Upper-bound conservative error
(see text for details). }
\end{tabular}
\end{table*}

Finally, we note that model non-LTE calculations performed in 
\citet{Lattanzi2020} and \citet{Bizzocchi2014} reveal that methanol 
lines 1--3 at 97 GHz are thermolised, but the $0_0 \to 1_{-1} E$ 
transition at 109 GHz is
sub-thermally excited even at the high gas density 
$n_{{\rm H}_2} \sim 1\times10^7$ cm$^{-3}$ in both sources
L183 and L1544.
However,  as shown in \citet{Lattanzi2020} and \citet{Bizzocchi2014}, 
this disagreement can be smoothed over 
by correcting the rate coefficients from the dataset in \citet{Rabli2010}
for the collisional transition connecting the upper state $0_0$
to the lower state $1_{-1}$. 
After that the observed brightness of
all four methanol lines is consistent with model calculations.
This means that the selected methanol lines trace, most probably,
 the same gas within the dark cloud cores L183 and L1544.


\subsection{{ \texorpdfstring{$\Delta\mu/\mu$}{Delta mu/mu} estimations 
between L183 and L1544}}
\label{Sec3-2}

To apply the pattern method to two objects L183 (cloud $a$)
and L1544 (cloud $b$), we converted the measured
(apparent, $\tilde{V}$) radial velocities of the  methanol
transitions listed in Table~\ref{T3} (denoted as $V_{LSR}$
in \citet{Lattanzi2020} and \citet{Bizzocchi2014})
into measured astronomical  
frequencies $\hat{f}$ using (\ref{Eq03}), 
and subsequently  into 
frequencies in the corresponding comoving reference frame $\tilde{f}$ 
 using (\ref{Eq07}).
For this frequency conversion, we used the mean
radial velocities $V_a = 2.40$ \kms\
 and $V_b = 7.18$ \kms, 
 calculated from lines 1-3 at a frequency of 97 GHz with $Q=1.0$.
 According to relation (\ref{Eq04}), 
such a choice of lines with $Q = 1$ does not lead to errors in the reference 
radial velocities $V_a$ and $V_b$ greater than 1.5 \kms~-- 
a value discussed earlier in 
Section~\ref{Sec2-2}~-- provided that $|\Delta\mu/\mu| < 5\times10^{-6}$.

These calculations were performed adopting two sets of 
laboratory rest frame
 frequencies, $f^a$ and $f^b$, from Table~\ref{T2}, 
in accordance with \citet{Lattanzi2020} and \citet{Bizzocchi2014}.
These two sets of frequencies are show in Table~\ref{T4}.
The frequency errors listed in this table
 were calculated taking into account the conservative 
uncertainty estimate 
(0.01 \kms)  for the radial velocities of the methanol lines, 
 discussed above in Section~\ref{Sec3-1}.

\begin{table*}[ht!]
\centering
\caption{The measured astronomical  frequencies $\hat{f}$ and 
the corresponding frequencies $\tilde{f}$ in
the comoving reference frame. 
The numbering of the methanol lines is the same as in Table~\ref{T2}.
 The 1$\sigma$ statistical errors
in the last digits are shown in parentheses. }
\label{T4}
\begin{tabular}{c c c}
\hline\\[-5pt]
No.& $\hat{f}$, MHz & $\tilde{f}$, MHz\\
\hline
\multicolumn{3}{c}{\bf L183}\\
1&96738.587(3)&96739.361(3)\\
2 &96740.600(3)&96741.374(3)\\
3 &96743.767(3)&96744.542(3)\\
4 &108893.091(4)&108893.963(4)\\
\multicolumn{3}{c}{\bf L1544}\\
1&96737.045(3)&96739.362(3)\\
2 &96739.058(3)&96741.375(3)\\
3 &96742.228(3)&96744.545(3)\\
4 &108891.358(4)&108893.966(4)\\
\hline
\end{tabular}
\end{table*}

Estimates of $\Delta \mu_{a,b}/\mu$
 between the two clouds $(a)$ and $(b)$ are
 obtained from pairs of methanol lines using equation (\ref{Eq10}).
In this procedure, line 4~-- with the highest sensitivity coefficient 
$(Q = 4.6)$~-- is chosen as the first (reference) line 
($\tilde {f}_{1,\gamma}$), while lines 1, 2, and 3~-- 
with $Q = 1.0$~-- are chosen successively as the second lines
($\tilde {f}_{2,\gamma}$).
Here, the index $\gamma$ still denotes cloud $(a)$ or $(b)$.
Thus, the frequencies from the third column of Table~\ref{T4} 
form three pairs of differences, 
($\tilde {f}_{4,a} - \tilde {f}_{j,a}$) and 
($\tilde {f}_{4,b} - \tilde {f}_{j,b}$), $j \in \{ 1, 2, 3 \}$, 
from which the three estimates of 
$\Delta \mu_{a,b}/\mu$
 shown in Table~\ref{T5} are obtained.
The uncertainties of the reported  $\Delta \mu_{a,b}/\mu$
values are calculated using a general 
error propagation formula (\ref{Eq37})
accounting for the correlation between individual pairs of frequency 
differences\footnote{The errors in \dmm\ caused by 
uncertainties in the sensitivity coefficients (see Table~\ref{T2}) 
do not exceed $2 \times 10^{-9}$ and were therefore not taken into 
account in the total error budget.}.  
The correlation coefficient $\kappa_{k,j}$~--
equation (\ref{Eq28})~--  is 
equal to 0.64 for all pairs of the frequency differences in this case.
The obtained mean value is 
$\langle  \Delta \mu_{a,b}/\mu \rangle = (-0.3 \pm 1.5)\times10^{-8}$,
which constrains $\mu$-variations 
between clouds $(a)$ and $(b)$ at the level of $1.5\times10^{-8}$.
This upper limit is in good agreement with results obtained for 
another dark cloud core, L1498, where variations 
in $\mu$ were constrained at the level of $2 \times 10^{-8}$
(\citealt{Dapra2017};
indicated is a $1\sigma$ confidence level in both cases).

\begin{table*}[ht!]
\centering
\caption{Estimates of $\Delta\mu_{a,b}/\mu$ 
between the dark cloud cores L183 and L1544, obtained using the pattern method.
The numbering of the methanol lines is the same as in Table~\ref{T2}.
}
\label{T5}
\begin{tabular}{c c}
\hline\\[-5pt]
Pairs &$\Delta\mu_{a,b}/\mu$\\
\hline
4-1&$(-0.5 \pm 1.7) \times 10^{-8}$\\
4-2&$(-0.5 \pm 1.7) \times 10^{-8}$\\
4-3&$(0.0 \pm 1.7) \times 10^{-8}$\\
\hline
\multicolumn{2}{l}{\footnotesize 
$\langle \Delta\mu_{a,b}/\mu\rangle = 
(-0.3 \pm 1.5) \times 10^{-8}$}
\end{tabular}
\end{table*}


\subsection{Reproducibility of \texorpdfstring{$\Delta\mu/\mu$}{Delta mu/mu} estimates}
\label{Sec3-3} 

The constraint on the variation of $\mu$ obtained in the previous 
Section~\ref{Sec3-2} can be tested in two ways: 
(1) by applying the pattern method to each of the clouds individually, 
using laboratory frequency measurements as the ``second cloud'', 
and (2) by applying the radial velocity method to each dark core
L183 and L1544.
Of course, in the general case, one should distinguish between these two
 tests if $\mu$ depends on local environmental conditions,
 as was noted at the beginning of Section~\ref{Sec2}.
However, the purpose of this sub-section is to show that \dmm\ does not 
differ from zero at the level of a few units times $10^{-8}$, 
regardless of the method used to estimate this quantity.

\subsubsection{The pattern method}
\label{Sec3-3-1}

First, we apply the pattern method using the astronomical frequencies 
$\tilde {f}$ from the third column of Table~\ref{T4} 
(data for cloud $a$ in the comoving rest frame) 
and the measured in \citet{Muller2004}
laboratory frequencies 
$f$ from the fourth column of Table~\ref{T2} (data for ``cloud'' $b$).
Note that the frequency errors for $\tilde {f}$ 
turned out to be approximately 1.7 times smaller than those
for $f$.

Using these datasets, we  construct frequency differences 
analogous to those in Section~\ref{Sec3-2} 
and calculate the values of $\Delta\mu/\mu$ and their errors.
The results obtained are shown in Table~\ref{T6}.
The corresponding quantities $\langle \Delta\mu/\mu \rangle$ 
listed in this table for each individual cloud are 
$(0.8 \pm 2.2) \times 10^{-8}$ for L183 and 
$(1.1 \pm 2.2) \times 10^{-8}$ for L1544.
Their mean values are consistent with each other within $1\sigma$.
The errors themselves, amounting to $2.2 \times 10^{-8}$, 
exceed by approximately a factor of 1.5 the error in 
the determination of the mean value 
$\langle \Delta\mu_{a,b}/\mu \rangle$ 
obtained in the previous Section~\ref{Sec3-2}, 
since laboratory frequencies were used in this case; 
the errors associated with these frequencies~-- as noted above~-- 
exceed the measurement uncertainties of the 
astronomical frequencies.

\begin{table*}[ht!]
\centering
\caption{Estimates of $\Delta\mu/\mu$ 
between the dark cloud cores L183, L1544 and
terrestrial measurements from \citet{Muller2004}, 
obtained using the pattern method.
The numbering of the methanol lines is the same as in Table~\ref{T2}. }
\label{T6}
\begin{tabular}{c c c}
\hline\\[-5pt]
Object & Pairs & $\Delta\mu/\mu$\\
\hline
{\bf L183} & 4-1 & $(0.2 \pm 2.5) \times 10^{-8}$\\
               & 4-2 & $(0.2 \pm 2.5) \times 10^{-8}$\\
               & 4-3 & $(2.0 \pm 2.5) \times 10^{-8}$\\[5pt]
{\bf L1544}&4-1 & $(0.7 \pm 2.5) \times 10^{-8}$\\
                &4-2 & $(0.7 \pm 2.5) \times 10^{-8}$\\
                &4-3 & $(2.0 \pm 2.5) \times 10^{-8}$\\
\hline
\multicolumn{3}{l}{\footnotesize $\langle \Delta\mu/\mu\rangle = 
(0.8 \pm 2.2) \times 10^{-8}$ for L183 }\\
\multicolumn{3}{l}{\footnotesize $\langle \Delta\mu/\mu\rangle = 
(1.1 \pm 2.2) \times 10^{-8}$ for L1544 }\\
\multicolumn{3}{l}{\footnotesize $\langle \Delta\mu/\mu\rangle = 
(1.0 \pm 1.6) \times 10^{-8}$\,\, averaged}\\
\end{tabular}
\end{table*}

Finally, combining the estimates of \dmm\ for L183 and L1544 yields an overall result of 
$\langle \Delta\mu/\mu \rangle = (1.0 \pm 1.6) \times 10^{-8}$ which is
also shown in Table~\ref{T6}.
This mean value is closer to the one obtained in 
Section~\ref{Sec3-2} precisely because of the larger sample size.
Thus, the pattern method provides a robust estimate of 
$\mu$ variability and its uncertainty.

\subsubsection{The radial velocity method}
\label{Sec3-3-2}

In our case, the application of the radial velocity method 
is based on the use of the measured radial velocities
$V_{LSR}$ (apparent velocities, $\tilde {V}$, 
in notation of Section~\ref{Sec2-1})
 listed in the second column of Table~\ref{T3}.
At the same time, as discussed  in Section~\ref{Sec3-1}, 
a radial velocity uncertainty of 0.01 \kms\ 
was adopted for all the methanol lines from  this table.

The estimates of \dmm\ were obtained  via equation (\ref{Eq05}),
which employs the difference between two values
$(\tilde {V}_i - \tilde {V}_j)$ 
for lines exhibiting~-- to the extent possible~--
the largest difference in sensitivity coefficients,
$|Q_j - Q_i| > 1$.
For each of the sources L183 and L1544, 
the first three methanol lines (numbered 1--3) of Table~\ref{T3} 
have identical sensitivity coefficients: $Q = 1.0$.
Therefore, we can average their radial velocities 
and treat the mean value as the first term in the 
numerator of equation (\ref{Eq05}) with $Q_1 = 1.0$.
Then the second term will be the fourth methanol line 
with $Q_2 = 4.6$, as it is illustrated in Table~\ref{T7}.

\begin{table*}[ht!]
\centering
\caption{$\Delta\mu/\mu$ estimates by the radial
velocity method. 
The  total statistical and systematic $1\sigma$ errors
in the last digits are shown in parentheses.
The numbering of the methanol lines is the same as in Table~\ref{T2}.
 }
\label{T7}
\begin{tabular}{l c c c c}
\hline\\[-5pt]
{\bf Object}& No. & $\tilde {V}$, km s$^{-1}$ & $Q$ & $\Delta\mu/\mu$\\
\hline
{\bf L183}& 1-3 & 2.397(13) & 1.0\\
& 4 & 2.35(2) & 4.6 &  $(4.4 \pm 2.2)\times10^{-8}$ \\[5pt]
{\bf L1544} &1-3 & 7.185(13) &1.0  \\
 & 4 & 7.17(2) &  4.6 & $(1.4 \pm 2.2)\times10^{-8}$ \\
 \hline
  & & & \multicolumn{2}{r}{\footnotesize
$\langle \Delta\mu/\mu\rangle = (2.9 \pm 1.6)\times10^{-8}$ }\\
\end{tabular}
\end{table*}

The radial velocity errors listed in Table~\ref{T7} 
include both  the adopted statistical error of 0.01 \kms\ 
and the laboratory measurement errors from \citet{Muller2004}
which are shown in the $4^{\it th}$ column of Table~\ref{T2}
(they are 0.015 \kms\ at 96.7 GHz and 0.019 \kms\ at 108.9 GHz 
in the velocity scale).

Since now these calculations do not contain correlated 
pairs of the radial-velocity differences, the uncertainties 
of \dmm\  were determined 
directly using the error propagation formula.
The results obtained  are presented in 
Table~\ref{T7}: 
$(\Delta\mu/\mu)_{\scriptscriptstyle\rm L183}  =
(4.4\pm2.2)\times10^{-8}$ and
$(\Delta\mu/\mu)_{\scriptscriptstyle\rm L1544}  =
(1.4\pm2.2)\times10^{-8}$.
The weighted mean of these two values gives
$\langle \Delta\mu/\mu \rangle = (2.9\pm1.6)\times10^{-8}$
which is also shown in Table~\ref{T7}.
 
In this case we come again to the conclusion that
the constraint on the variations of $\mu$ 
turns out to be virtually identical to the upper limits 
established using the pattern method.

One more conclusion can be drawn from the results obtained.
Since the methanol lines do not exhibit a shift in the parameter 
$\mu$ at the level of $1.6 \times 10^{-8}$,
we can slightly refine their frequencies by averaging
the measured values of $\tilde {f}$
(column 3, Table~\ref{T4})
in the comoving frames of the L183 and L1544 clouds.
 Then the averaged frequencies and their uncertainties are as follows:
96\,739.362(2), 96\,741.375(2), 96\,744.544(2), and 108\,893.965(3) MHz.
They can be used as reference frequencies in further studies of 
$\mu$ variations along the direction Galactic center-anticenter.

\section{Discussion}
\label{Sec4}

Summarizing the work performed, let us first emphasize
 the following points. 
All three estimates of  $\langle \Delta\mu/\mu \rangle$ 
 in the dark cloud cores L183 and L1544 
constrain the variation of $\mu$ 
with practically the same level of  uncertainty:
$\langle \Delta\mu/\mu \rangle_1 = (2.9\pm1.6)\times10^{-8}$
according to the radial velocity method;
$\langle \Delta\mu/\mu \rangle_2 = (1.0\pm1.6)\times10^{-8}$
according to the pattern method, 
with an Earth-based laboratory serving as the ``second'' object; and
$\langle \Delta\mu_{a,b}/\mu \rangle_3 = (-0.3\pm1.5)\times10^{-8}$
based on the pattern method applied to L183 and L1544.

In these calculations, a good convergence of the errors~--
$\sigma_1 = \sigma_2 = 1.6\times10^{-8}$ and 
$\sigma_3  = 1.5\times10^{-8}$~-- is explained by the fact that 
the uncertainties in the astronomical frequencies of the methanol lines 
(3--4 kHz, Table~\ref{T4}) 
and the corresponding laboratory errors 
(5--7 kHz, Table~\ref{T2})
do not differ significantly from one another.

As for the mean values themselves~--
$\langle \Delta\mu/\mu \rangle_1 = 2.9\times10^{-8}$ and
$\langle \Delta\mu/\mu \rangle_2 = 1.0\times10^{-8}$~-- 
although they are consistent within the $1\sigma$
uncertainty interval, but remain highly dependent on the choice 
of reference frequencies and can therefore deviate in a wider range.
We previously noted in Section~\ref{Sec3-1}, that
the work by \citet{Lattanzi2020} utilized theoretically determined 
rest-frame reference frequencies \citep{Xu2008},
whereas  \citet{Bizzocchi2014} employed measured
laboratory frequencies \citep{Muller2004}
to calculate the radial velocities listed in Table \ref{T3}.

A more striking example of such deviations 
of the mean $\langle \Delta\mu/\mu \rangle$
values is presented, in particular, in  
\citet{Dapra2017}, which analyzes the methanol spectrum toward
the dark cloud core L1498~-- a region consisting of two peaks:
 L1498-1 and L1498-2.
Spectral data were also obtained with the IRAM 30-meter telescope, 
but with a resolution more than ten times better
than that of the L183 and L1544 observations in \citet{Lattanzi2020}
and \citet{Bizzocchi2014}, respectively.
Using the calculated frequencies from \citet{Xu2008}, 
the following estimates were obtained:
$\langle \Delta\mu/\mu \rangle_{\scriptscriptstyle\rm L1498-1} 
= (-3.2\pm2.0)\times10^{-8}$, 
and
$\langle \Delta\mu/\mu \rangle_{\scriptscriptstyle\rm L1498-2} 
= (-3.8\pm6.6)\times10^{-8}$.
However, the laboratory frequencies from 
\citep{Muller2004,Tsunekawa1995}, 
when used to process the same spectral data, yielded
$\langle \Delta\mu/\mu \rangle_{\scriptscriptstyle\rm L1498-1} 
= (3.6\pm14.5)\times10^{-8}$, 
and
$\langle \Delta\mu/\mu \rangle_{\scriptscriptstyle\rm L1498-2} 
= (5.6\pm21.4)\times10^{-8}$.
Similar examples of the dependence of estimates of the 
weighted mean values 
$\langle \Delta\mu/\mu \rangle$ on the choice of frequencies 
in the rest frame are presented in 
\citet{Levshakov2022}, \citet{Vorotyntseva2025}, 
\citet{Vorotyntseva2026}.

It is evident that the pattern method is not subject to such ambiguities 
with reference frequencies leading to biased results,
 since it is applied directly to astronomical spectra.
From this point of view, the pattern method should provide more 
robust estimates of  \dmm\ compared to other procedures.

Next, when considering the ultimate accuracy for probing
a possible variation of $\mu$ based on radio-astronomical observations 
of methanol lines, it is necessary to take into account the hyperfine 
structure of these lines, as was noted above in Section~\ref{Sec3-1}.
Recent model calculations 
for two methanol transitions~-- a pure rotation
 $2_0 \to 1_0 A^+$ at 96.741 GHz \citep{Dapra2017},
and a torsion-rotation
$3_{-1} \to 2_0 E$ at 12.178 GHz \citep{Cozijn2026}~-- 
have shown that the potential shift
 of the central frequency of these lines 
 due to hyperfine structure is less than 1 kHz under conditions 
of thermal line broadening.

Let us assume that 1 kHz is the limit of astronomical  uncertainty
for determining line centers.
Then, in the case of methanol transitions  considered, e.g., in 
Section~\ref{Sec3-1} (Table~\ref{T2}), 
the pattern method~-- applied to a single pair of frequency differences 
(the function $\varphi_{\rm II}$ in equation (\ref{Eq10}))~-- 
yields an error of $5 \times 10^{-9}$.
However, when using three frequency differences 
(4-1, 4-2, and 4-3) with the correlation coefficient of 
$\kappa = 0.5$ and  $|\Delta Q| = 3.6$ 
in this case, formula (\ref{Eq37}) 
restricts the  uncertainty of determining the mean value 
$\langle \Delta\mu/\mu \rangle$ to a level of $3\times10^{-9}$.

Thus, it can be assumed that a limiting  uncertainty
of $\sim 10^{-9}$ is fully achievable in astronomical measurements 
using the pattern method, given that other possible combinations 
of frequency differences may include methanol transitions that differ 
in sensitivity coefficients by 
a factor of $|\Delta Q| \ga 10$.

\section{Conclusion and outlook}
\label{Sec5}

In the present study of radio-astronomical methanol (CH$_3$OH) lines, 
we tested a new procedure~-- the pattern method~-- to investigate 
hypothetical variations in elementary particle  masses  in the Galactic disk.
This method is free from the ambiguity associated with the choice of 
rest-frame reference frequencies and allows for 
a several-fold increase in the  uncertainty of estimating 
 \dmm\ compared 
to the more traditional radial velocity method.
Moreover, estimates of the mean values of 
$\langle \Delta\mu/\mu \rangle$ 
are  less susceptible
to biases induced by the choice of specific 
reference frequencies.
However, it should be noted that the pattern method has its own 
scope of application and is primarily intended for searching for possible 
correlations of \dmm\ with the dark matter density distribution on galactic scales.

In conclusion, the main results obtained in this work 
are summarized below.

\begin{enumerate}
\item 
A detailed description of the pattern method is presented, along 
with a comparison with the more traditional radial  velocity method
used to probe variations of the parameter
 $\mu = m_{\rm e}/m_{\rm p}$~-- the electron-to-proton
mass ratio~--  in the Galaxy.
It is shown that the pattern method yields  statistical errors in estimating 
$\mu$ variations that are several times smaller than those of 
the radial velocity method.

\item 
The pattern method was tested using methanol lines at 97 and 109 GHz
observed toward  the dark cloud cores
L183 \citep{Lattanzi2020} and L1544 \citep{Bizzocchi2014}.
A comparison of frequency differences for the same methanol lines 
in the spectra of these two molecular clouds
 constrains possible variations in $\mu$ to a level of 
 $\Delta\mu/\mu = (-0.3 \pm  1.5) \times 10^{-8}$
 (at the $1\sigma$ confidence level, C. L.).
The resulting upper limit  
$|\Delta\mu/\mu| < 1.5 \times 10^{-8}$
for the region distant from the Galactic center ($D_{GC} \ga 8$ kpc) 
is  the most stringent and robust constraint
obtained so far  from both  Galactic and 
extragalactic methanol spectra.

\item 
 As a check for reproducibility, the 
pattern method was also applied to laboratory measurements 
in conjunction with observed spectra of the objects L183 and L1544, 
yielding an upper limit on 
$\Delta\mu/\mu =  (1.0 \pm 1.6) \times 10^{-8}$
($1\sigma$ C. L.).
 
\item 
A constraint on variations in $\mu$, 
obtained using the traditional radial velocity method and 
establishing an upper limit 
on $\Delta\mu/\mu = (2.9 \pm 1.6)\times10^{-8}$ ($1\sigma$ C. L.), 
serves as an example.
It is noteworthy that the discrepancy between the 
mean $\langle\Delta\mu/\mu\rangle$ values 
obtained via the radial velocity and pattern methods 
($2.9\times10^{-8}$ and $1.0\times10^{-8}$, respectively) 
stems from the use of two different sets of rest-frame 
reference frequencies in these calculations.

\item
Slightly refined  rest-frame
astronomical frequencies and their
uncertainties were obtained for the methanol lines listed in the fourth 
column of Table~\ref{T2}:
96\,739.362(2), 96\,741.375(2), 96\,744.544(2), and 108\,893.965(3) MHz.

\item
For the methanol lines considered in this work,
with a sensitivity coefficient difference  $|\Delta Q| = 3.6$,
the limiting 
 uncertainty of the pattern method was determined to be $3 \times 10^{-9}$. 
This limit can be further improved by considering a set of other 
methanol lines characterized by larger differences in 
sensitivity coefficients ($|\Delta Q| \ga 10$).

\end{enumerate}

As a final remark, 
it should be noted that, among the molecules discovered in the 
dense molecular clouds of the Galactic interstellar medium, the 
triply deuterated methanol (CD$_3$OH) stands out due to its 
exceptionally high 
sensitivity to variations in $\mu$.
In particular, the low-frequency lines of CD$_3$OH 
are characterized by, e.g., the following values of $Q$:
$-300\, (2_2\to1_1E, 1.202\, {\rm GHz})$,
$+47\, (1_1\to2_0E, 1.424\, {\rm GHz})$,
$-84\, (10_{-2}\to9_{-3}E, 2.754\, {\rm GHz})$,
$+73\, (3_0\to4_{-1}E, 4.011\, {\rm GHz})$, etc. 
(for more CD$_3$OH transitions, see 
\citet{Jansen2011}; \citet{Vorotyntseva2024b}; \citet{Jansen2013}). 

A large number of well-resolved CD$_3$OH lines were detected  
toward the low-mass protostar IRAS 16293--2422 in the frequency 
ranges of 156--161 GHz  \citep{Parise2004}
and 329--363 GHz \citep{Ilyushin2022}.

If low-frequency transitions are detected in the CD$_3$OH molecule 
during future studies, this will open up the possibility of testing for 
variations in $\mu$ at the $1\times10^{-9}$ level by the pattern method, 
even with moderate spectral resolution ($\Delta_{ch} \sim 0.5$ \kms) and 
line-center determination  uncertainty 
($\sigma_V \sim \frac{1}{2}\Delta_{ch}$).
Moreover, the pattern method can also be extended to observations 
of extragalactic sources, where one of the clouds~-- $(a)$ 
or $(b)$~-- is a high-redshift object,
and the other is a cloud of the Galactic disk.

\appendix

\section{Correlation coefficient between the differences of 
random variables}
\label{AA}

In this section we will derive formula (\ref{Eq34}).
Let us begin with the definition of the covariance 
of two random variables, x and y:
\begin{equation}
Cov(x,y) = E(xy) - E(x)E(y)\, ,
\label{A1}
\end{equation}
where $E$ is the mathematical expectation value.

\noindent
This definition assumes that the random variables have finite variances:
\begin{equation}
Var(x) = E(x^2) - E^2(x) \equiv \sigma^2_x < \infty ,
\label{A2}
\end{equation}
and same for  $y$.

Next, if we define new random variables
$$
x^\ast = \frac{x-E(x)}{\sigma_x}\,\,\, {,}\,\,\,
y^\ast = \frac{y-E(y)}{\sigma_y}\, ,
$$
then their covariance is called the correlation coefficient:
\begin{equation}
\kappa_{x,y} \equiv Cov(x^\ast,y^\ast) = \frac{Cov(x,y)}{\sigma_x \sigma_y}\, ,
\label{A3}
\end{equation}
i.e.,
\begin{equation}
Cov(x,y) = \kappa_{x,y}{\sigma_x \sigma_y}\, .
\label{A4}
\end{equation}

Now consider a sequence of independent random variables 
$v_0, v_1, v_2, v_3, \ldots$ with their associated errors
$\sigma_0, \sigma_1, \sigma_2, \sigma_3, \ldots$
Since they are independent, for any pair $v_i, v_j\,\, (i\neq j)$, 
their covariance is zero: $Cov(v_i, v_j) = 0$.

\noindent
Let in a new sequence of random variables $a_1, a_2, a_3, \ldots$ 
the variable
$v_0$ be a reference point:
\begin{equation}
a_1 = v_1-v_0\, , a_2 = v_2-v_0\, , a_3 = v_3-v_0\, \ldots 
\label{A5}
\end{equation}
The sequence (\ref{A5})
will no longer consist of independent random variables, 
since each of them is linked to the reference point $v_0$.
Let us find the covariance between different values 
of this series, e.g., between $a_1$ and $a_2$:
\begin{equation}
Cov(a_1,a_2) = E(a_1a_2) - E(a_1)E(a_2)\, .
\label{A6}
\end{equation}
After substituting the expressions for $a_1$ and $a_2$ and 
calculating the mathematical expectation values, we obtain
\begin{equation}
Cov(a_1,a_2) = Var(v_0) = \sigma^2_0\, .
\label{A7}
\end{equation}

\noindent
On the other hand, according to (\ref{A4}), the covariance 
between $a_1$ and $a_2$ can be written as
\begin{equation}
Cov(a_1,a_2) = \kappa_{1,2}{\sigma_{a_1} \sigma_{a_2}}\, .
\label{A8}
\end{equation}
In this expression, the errors 
$\sigma_{a_i} = \sqrt{\sigma^2_i + \sigma^2_0}$,\,\,\, 
$i \in \{1, 2$ \}.
Comparing (\ref{A7}) and (\ref{A8}), we obtain the final form 
of the correlation coefficient between $a_1$ and $a_2$:
\begin{equation}
\kappa_{1,2} = 
\left[ \left( 1+\sigma^2_1/\sigma^2_0 \right)  
\left(1+ \sigma^2_2/\sigma^2_0 \right) \right]^{-1/2}\, .
\label{A9}
\end{equation}

\noindent
Note that if  all measured quantities have the same 
uncertainty
$\sigma$, then  $\kappa_{i,j} = 0.5$.

\section{Frequency scale calibration errors}
\label{BB}

This section evaluates the magnitude of possible systematic 
frequency-scale shifts between the subbands containing the methanol lines.
Identical setups were used for observations of the dark cloud
cores L183 \citep{Lattanzi2020} and L1544 \citep{Bizzocchi2014} with 
the IRAM 30-meter telescope.
Specifically, during the observations of L183, the entire frequency 
range was divided into eight subbands: 83.8--86.6, 87.0--89.9, 92.6--94.4,
95.9--97.7, 99.4--102.3, 102.7--105.6, 108.3--110.1, and 111.6--113.4 GHz.
Therefore, lines 1--3 from Table~\ref{T2} fall into the fourth subband 
(95.9--97.7 GHz), while line 4 falls into the seventh subband 
(108.3--110.1 GHz).

Under such  obstacles,
to account for possible systematic frequency shifts between 
different subbands caused by frequency scale calibration errors, 
it is preferable to use molecular lines with identical sensitivity 
coefficients $Q$~-- measured in the laboratory with high  precision
and distributed across the entire frequency range covered 
by astronomical observations.

Carbonyl sulfide (OCS)  may be the most suitable candidate among 
those whose lines were observed in L183 in the study by 
\citet{Lattanzi2020}.
For this molecule, certain frequencies have been measured with high 
precision, all its transitions are purely rotational (implying equal 
sensitivity, $Q = 1.0$),
do not exhibit hyperfine splitting (since the nuclei have a zero nuclear
spin, $I = 0$),
 and the observed lines are grouped into distinct subbands.

Table~\ref{TB1} lists the transition quantum numbers, 
measured laboratory frequencies and their 
uncertainties taken from the {\it Splatalogue} database 
for the OCS molecule, 
as well as the line radial velocities from Table~B.1 of 
\citealt{Lattanzi2020}. 

\begin{table*}[ht!]
\centering
\caption{Spectroscopic parameters of the detected OCS transitions and
their measured radial velocities toward the dark cloud core L183  
\citep{Lattanzi2020}. The 1$\sigma$ errors
in the last digits are shown in parentheses.}
\label{TB1}
\begin{tabular}{l c c c}
\hline\\[-5pt]
\multicolumn{1}{l}{Transition} &$f^\ast$,& $\sigma_f,$ & $V_{LSR}$,\\
$J_{u} \to J_{\ell}$ &MHz& m~s$^{-1}$ & km~s$^{-1}$\\
\hline
{$7 \to 6$}&85139.1032(7)&2.5 & 2.41(1)\\   
{$8 \to 7$}&97301.2085(1)&0.3 &2.42(1)\\ 
{$9 \to 8$}&109463.063(5)& 13.7 & 2.43(1)\\ 
\hline
\multicolumn{4}{l}{\footnotesize
$^\ast${\it https://www.splatalogue.online/\#/advanced/ }}
\end{tabular}
\end{table*}

Table~\ref{TB1} shows that all three OCS transitions~-- 
despite lying in three different subbands~-- 
have radial velocities that 
coincide with each other within $1\sigma$ 
of combined uncertainties.
It is also important that the two OCS lines at 97.301 GHz from
the fourth subband and at 109.463 GHz  from
the seventh subband
are located near the methanol lines at 
97 GHz  and 108.893 GHz
 (lines 1--3 and 4 in Table~\ref{T2}, respectively).
 Since the difference
in radial velocities for these two OCS lines is
$\Delta V = 0.01 \pm 0.01$ \kms, 
it indicates the absence of systematic frequency-scale shifts 
between the fourth and seventh subbands that 
would significantly exceed the obtained precision estimate 
(0.01 \kms),
leading to a bias in the radial velocity differences of methanol lines
beyond this level of uncertainty.

\begin{acknowledgements}

 The authors would like to thank the anonymous reviewer
for his/her constructive comments. 

The experimental data used in this article 
are publicly available in \citet{Lattanzi2020} and \citet{Bizzocchi2014}.

This work was funded by the budgets of Electrotechnical University 
``LETI'' and the Ioffe Institute.
No additional grants were received for conducting or supervising this specific study.

\end{acknowledgements}

\bibliographystyle{raa}
\bibliography{ms2026-0656}

\end{document}